\documentclass{aa}  

\usepackage{graphicx}
\usepackage{txfonts, textcomp}
\usepackage{placeins}
\usepackage{lipsum}                                  
\usepackage{lscape}                                                       
                                
\usepackage{hyperref}
\usepackage{tabularx}
\usepackage{array}
\usepackage{xcolor}
\begin{document}
\renewcommand{\today}{November 6, 2026}

   \title{First scattered-light imaging of HD 170773: HST/STIS observations and disk morphology}

\author{Emmanouil Smpokos\inst{1,2,3}\corrauth{smpokos@strw.leidenuniv.nl}
    \and Paul Kalas\inst{2,4,5,6}%\corrauth{kalas@berkeley.edu}
    \and Thomas M. Esposito\inst{4,5}\email{tesposito@berkeley.edu}
    \and Gaspard Duchene\inst{4,7}\email{gaspard.duchene@univ-grenoble-alpes.fr}
    \and Sebastian Marino\inst{8}\email{sebastian.marino.estay@gmail.com}
    \and Mark C. Wyatt\inst{9}\email{wyatt@ast.cam.ac.uk}
    \and Luca Matra\inst{10}\email{lmatra@tcd.ie}
    \and Brenda C. Matthews\inst{11,12}\email{brenda.matthews@nrc-cnrc.gc.ca}
    \and Robert J. De Rosa\inst{13}
}

\institute{Leiden Observatory, Leiden University, Postbus 9513, 2300 RA Leiden, The Netherlands
    \and Institute of Astrophysics, Foundation for Research and Technology-Hellas, Plastira 100, Vasilika Vouton, 70013 Heraklion, Greece
    \and Department of Physics, University of Crete, 70013 Heraklion, Greece
    \and Department of Astronomy, University of California, Berkeley, CA 94720, USA
    \and SETI Institute, Carl Sagan Center, Mountain View, CA 94043, USA
    \and Institute of Astrobiology, U.R.I.C., University of Crete, Voutes Campus, 70013 Heraklion, Greece
    \and Univ. Grenoble Alpes, CNRS, IPAG, 38000 Grenoble, France
    \and Department of Physics and Astronomy, University of Exeter, Stocker Road, Exeter EX4 4QL, UK
    \and Institute of Astronomy, University of Cambridge, Madingley Road, Cambridge CB3 0HA, UK
    \and School of Physics, Trinity College Dublin, the University of Dublin, College Green, Dublin 2, Ireland
    \and Herzberg Astronomy \& Astrophysics, National Research Council of Canada, 5071 West Saanich Road, Victoria, BC, V9E 2E9, Canada
    \and Department of Physics \& Astronomy, University of Victoria, 3800 Finnerty Rd, Victoria, BC V8P 5C2, Canada
    \and European Southern Observatory, Alonso de Córdova 3107, Vitacura, Santiago, Chile
}

   \date{Received 28 May 2026}

% \abstract{}{}{}{}{}
% 5 {} token are mandatory
 
  \abstract 
   {Circumstellar debris disks are sustained by ongoing collisional processes that provide information about the formation and evolution of planetary systems. HD 170773, a nearby F5V star at 37 pc, hosts a large and narrow debris belt resolved at millimeter wavelengths by ALMA.}
  %aims heading 
  {We targeted HD 170773 with HST/STIS to obtain high-contrast coronagraphic images of the system in the optical with the aim of detecting the debris disk in scattered light to better characterize its properties at 3.7 au resolution.}
  % methods heading 
   {We observed HD 170773 and a point-spread function (PSF) reference star in order to achieve high contrast, revealing the faint scattered light from micron-sized grains. We modeled the disk geometry through iterative illumination correction, ellipse fitting, and deprojection. We then examined the azimuthal and radial flux-density profiles to characterize the disk morphology and search for asymmetries.}
  % results heading 
   {The disk brightness is approximately axisymmetric, with a radius of $194.6 \pm 0.8$ au, a position angle of $112.6^{+2.2}_{\text{-} 2.3}$ $\degr$, and an inclination of $25.5 ^{+1.0}_{\text{-} 1.1}$ $\degr$, with its geometric center matching the stellar position. A narrow region to the southwest has decreased flux density, which suggests a local deficit of scattering material. Radially, the belt exhibits a plateau of surface brightness between 175 and 200 au and both the inner and outer edges have very steep profiles.}
  % conclusions heading
   {Our results provide a detailed characterization of HD 170773’s disk morphology and offer a benchmark for studies of large, narrow debris rings and their connections to exoplanetary systems. HD 170773 is unusual because the dust scattering phase function appears isotropic in the 65$\degr$--115$\degr$ scattering angle range and the surface brightness plateau indicates a dust surface density in the birth ring that increases as the square of the radius, which is predicted from models of collisional erosion and local stirring.}


   \maketitle
   \nolinenumbers
%%%%%%%%%%%%%%%%%%%%%%%%%%%%%%%%%%%%%%%%%%%%%%%%%%%%%%%%%%%%%%
\section{Introduction}
Dusty debris disks provide evidence that planetary system formation created a circumstellar reservoir of larger solid bodies undergoing continuous collisional erosion \citep{Hughes/Gaspard}. Unlike gas-rich protoplanetary disks, these collisional cascades reduce the material to dust. Debris disks are distinguished by their optically thin nature at most wavelengths, which allows all dust grains to be observed in scattered light and thermal emission \citep{Hughes/Gaspard}. These debris disks often exhibit multiple components, similar to our Solar System's Kuiper Belt, with evidence indicating that planets play an important role in sculpting the disk structure \citep{Wyattkenedy, Shannon_2016}. 

\begin{table*}[t!]
\caption{\label{tab:observations}HST/STIS coronagraphic observations of HD~170773 and the PSF reference star.}
\centering
\begin{tabular}{lcccc}
\hline\hline
Target & Orientation (\degr) & Exposures & Exp. time (s) & Image ID \\
\hline
HD~170773     & $-134.945$ & 28 & 1036 & OF9x05010--40 \\
              & $-106.945$ & 28 & 1036 & OF9x06010--40 \\
              & $-119.945$ & 28 & 1036 & OF9x08010--40 \\
PSF-HD~153377 & $-155.108$ & 14 & 1638 & OF9X07010--20 \\
\hline
\end{tabular}
\end{table*}

HD 170773 is a nearby ($37.02 \pm 0.06$ pc; \citealt{BailerJones}) F5V star \citep{Gray} with an age of $\sim$125 Myr \citep{nielsen19a},  which hosts a debris disk with a fractional infrared dust excess, $L_{dust} / L_{bol}$ $\simeq$ 5.0$\pm0.1\times10^{-4}$ \citep{SadakaneNishida, nilsson10a, moor15a, Sepulveda_2019}. The disk was first well-resolved at millimeter wavelengths by Atacama Large Millimeter/submillimeter Array (ALMA) as part of the REsolved ALMA and SMA Observations of Nearby Stars (REASONS) Survey \citep{Sepulveda_2019}. It was more recently observed as part of the ALMA survey to Resolve exoKuiper belt Substructures (ARKS) \citep{MarinoARKS}, which measured a ring with a radius of $192\pm2$ au and a width of $66\pm4$ au when fit with a Gaussian surface density profile. HD 170773 joins only three other known F-type stars—including HR 8799—that host debris disks $>$$100$ au radius (e.g., \citet{Matra2018}). The disk appeared nearly axisymmetric, with a major axis position angle (PA) of $113\pm3\degr$, an inclination of $33\pm2\degr$, and the geometric center of the disk aligned with the stellar position \citep{MarinoARKS}.

Here we present the first detection of the HD 170773 debris belt in optical scattered light using Hubble Space Telescope / Space Telescope Imaging Spectrograph (HST/STIS) coronagraphy. An HST/STIS resolution element of 0.1$\arcsec$ (two pixels) corresponds to 3.7 au at the distance of HD 170773, which enables a detailed analysis of its spatial morphology and potential asymmetries, including stellocentric offsets and sharpness of the inner edge \citep{Hughes/Gaspard, Wyatt}. These optical data complement existing ALMA observations by offering three times higher resolution images and by tracing small, micron-sized grains that dominate scattered light, allowing us to directly compare the spatial distributions of dust populations of different sizes and investigate the dynamical processes that shape the disk \citep{MacGregor_2018, MacGregor_2019, Geiler2019}.

The remainder of this paper is organized as follows. Section 2 describes the observations and the data reductions procedures used to obtain the resolved disk images. Section 3 presents the methodology, results, and analysis, together with the discussion and Sect. 4 summarizes our conclusions.

\section{Observations and data reduction}

We observed HD 170773 and a point-spread function (PSF) reference star (HD 153377), under the Program ID GO-17479 at optical wavelengths on 28 April 2025 UT using HST/STIS, which has a filterless 1024$\times$1024 CCD (bandpass 0.2--1.0 $\mu$m, pivot wavelength 0.586 $\mu$m) with 0.05075$\arcsec$ pixels \citep{nguyen21a}. The HD 170773 observations were conducted over three orbits using three different spacecraft roll angles to rotate the telescope's field of view, thus rotating both the diffraction spikes and the focal plane occulting wedges to three different PAs on the sky (Table~\ref{tab:observations}). The WEDGEA1.8 occulter was used to block the central starlight for all exposures.

\begin{figure*}[t!]
    \sidecaption
    \includegraphics[width=12cm]{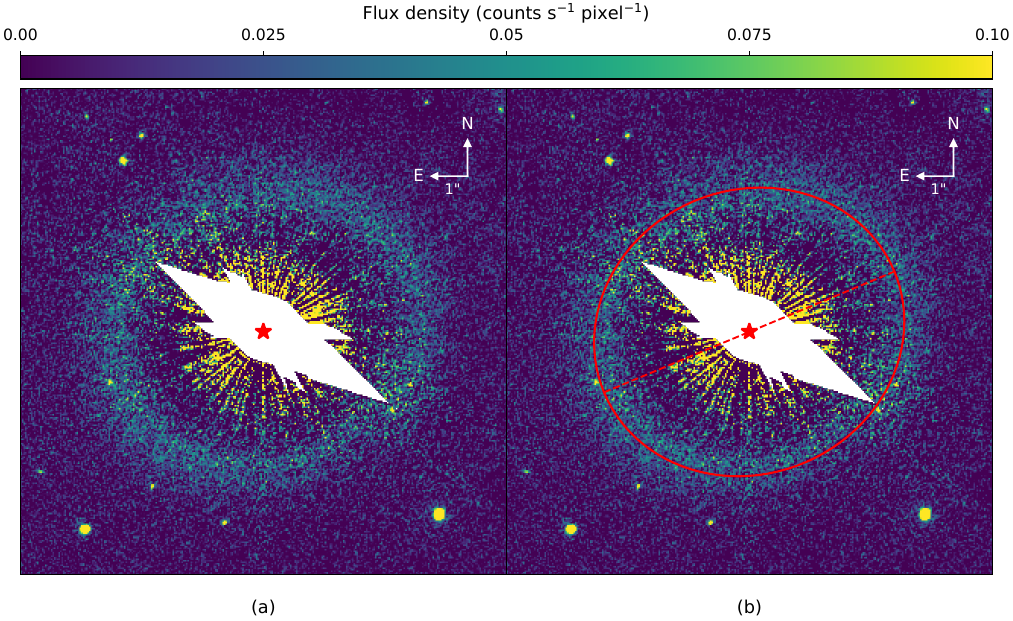}
    \caption{Images showing our HST/STIS coronagraphic observations of the HD~170773 debris disk, on a linear scale. (a) Final processed image produced by \texttt{alicesaur}, revealing scattered light from a nearly face-on debris disk. PSF residuals from the central star are visible in the disk's interior region. The red star symbol marks the stellar position. (b) The same image with the best-fit ellipse overlaid (solid red curve) and the line of nodes (dashed red line), which visually confirm the disk's slight elliptical geometry in the sky plane. The ellipse semi-major axis extends to 194.6 au.} 
    \label{fig:combined}
\end{figure*}

Each HD 170773 orbit consisted of four science exposures of 259 seconds each (a total of 1036 s per orbit), with GAIN=4 and CR-SPLIT=7 for cosmic ray rejection.  These exposure times were selected to optimize sensitivity to faint circumstellar material while avoiding detector saturation from the primary star's PSF. Additionally, on the same day, a fourth orbit was dedicated to observations of the PSF reference star HD 153377, which is of a similar spectral type (F2/3V) to HD 170773, using the same camera configuration. These reference observations were used to subtract the PSF from the science images—a critical process for distinguishing true circumstellar features from the host star's light, instrumental artifacts, and diffraction patterns.

The data were processed using \texttt{alicesaur}\footnote{https://github.com/tmesposito/alicesaur}, an open-source, Python-based data reduction pipeline for HST/STIS high-contrast, coronagraphic images. It uses telescope calibration data to calibrate the raw FITS images and then features steps for bad-pixel correction, charge transfer efficiency correction, and geometric distortion correction. \texttt{Alicesaur} employs the \texttt{stis\_cti} Python package from Space Telescope Science Institute (STScI), which implements the \citet{anderson10a} pixel-based charge transfer inefficiency (CTI) correction and then runs the remaining calibration steps using \texttt{calstis} from the \texttt{stistools} package (Hack, W., et al. 2018, STIS Python User Tools \footnote{https://stistools.readthedocs.io/en/latest/} (Baltimore, MD: STScI).

\texttt{Alicesaur} aligns images to a common stellar position, performs background sky subtraction, and combines cosmic-ray split (CR-SPLIT) sub-exposures. It then performs flux calibration (1 count s$^{-1}$ pixel$^{-1}$ = 4.55$\times10^{-7}$ Jy; \citealt{schneider16a}), masks image components such as the occulting wedges, diffraction spikes, and background stars. Finally, it subtracts the PSF via reference differential imaging (RDI) or angular differential imaging (ADI), and creates an astrometric reference frame based on Gaia stars detected in the field of view.

After the PSF subtraction, any azimuthally symmetric residual light can be sampled to subtract a second radial profile. The user can define the inner and outer radii ($r$) and provide a list of PAs that set the centers and half-widths of the radial sampling wedges. In our reduction, $r_{in}$ and $r_{out}$ were set to 1.77$\arcsec$ (65.7 au) and  6.85$\arcsec$ (253.4 au), respectively.
At the end of the pipeline, all processed images are de-rotated to orient north up and averaged with equal weights into a final image.

\texttt{Alicesaur} creates an error map by first computing the surface brightness uncertainty in each pixel of the individual derotated, PSF-subtracted images. Those pixel uncertainties are calculated as the quadratic sums of a pixel’s Poisson noise and background noise in units of electrons. For a low inclination disk like HD 170773 in which the disk brightness is conflated with the background noise in the region of interest, we estimate the background noise as the standard deviation of the pixel electron counts in regions of the image far from that region and the host star. Once this is completed for all individual images, we use the fractional uncertainties to convert the per-image error maps to units of surface brightness and then propagate them to the final error map via a standard error of the mean to match the final combined image. Systematic uncertainties from the PSF subtraction are not included in these error maps.

After completing the processing steps described above and in Section~\ref{sec:methodoly_sec}, we computed the median radial profile of the flux density in the deprojected image. In the background sky region (radii $> 280$ au), the flux density values had a small positive value ranging between $10^{-1}$ and $10^{-2}$ counts s$^{-1}$ pixel$^{-1}$. Therefore, we corrected the image data by subtracting the median background value measured in the original image data provided by \texttt{alicesaur}, as shown in Figure~\ref{fig:combined}. Repeating the measurement after this correction yielded a new median value of approximately $10^{-3}$ counts s$^{-1}$ pixel$^{-1}$, which we considered satisfactory for our analysis.

The left image in Figure~\ref{fig:combined} shows a well-defined debris disk in scattered light surrounding HD 170773. It has a ring-like structure with radius $\sim$5.3$\arcsec$ ($\sim$195 au), detected at all azimuths, with an elliptical shape consistent with the structure resolved by ALMA \citep{Sepulveda_2019, MarinoARKS}. A dip in brightness and a narrowing of the disk is noticeable at PA$\sim$210$\degr$, which reveals a possible asymmetry in the dust distribution or a phase function effect. This dip appears independently in the PSF-subtracted data for two orbits of observations obtained at two different roll angles, whereas for the third orbit the region is obscured by the occulting wedge (Figure~\ref{fig:2x2_projected}).

The inner region at $<$1.77$\arcsec$ radius from the star shows significant PSF-subtraction residuals. \citet{Sepulveda_2019} tentatively identified an inner dust component from a $3.6\sigma$ excess at $24~\mu\mathrm{m}$. As our inner working angle is 1.77$\arcsec$ due to the residual noise, future optical and near infrared (NIR) observations with a smaller inner working angle would be needed to probe the geometry of this possible inner dust component.

To accurately analyze the intrinsic morphology and surface brightness distribution of the disk, we need to deproject the image to correct for the viewing inclination. This allows us to recover the disk’s true face-on geometry, which minimizes projection effects that can obscure or distort azimuthal structures. In order to do that, we followed a similar method to \citet{stark14}, with a few alterations.

\subsection{Methodology}
\label{sec:methodoly_sec}

\subsubsection{Illumination correction and initial estimate}

To be able to fit an ellipse, a metric is required to trace the surface density of the debris ring. Since the inner and outer edges are not sharply defined, the peak surface brightness is suitable, but this metric is lacking as it is systematically shifted inward due to the inverse square law $1/r^2$ of stellar illumination. To correct for this effect, we multiplied the initial image by $r^2$, where $r$ is the true stellocentric distance in the disk plane. Under the assumption that the disk is optically thin and geometrically flat, this transformation yields the peak surface density, providing an ideal metric and simultaneously reducing the stellar light residuals allowing for a better ellipse fit, as a few points were affected by it.

However, determining $r$ requires knowledge of the deprojected geometry, which in turn depends on fitting an ellipse to a surface density distribution. Yet obtaining the surface density itself relies on applying the $r^2$ correction. To resolve this, we adopted an iterative approach: we began with an initial estimate for the disk geometry, applied the corresponding $r^2$ correction to approximate the surface density, and then performed the ellipse fitting on this corrected image.

We began by sampling the disk's sky plane flux density along wedge-shaped radial ``cuts'' around the star in steps of 3$\degr$, excluding the angular regions at the occulting wedge tips ($\text{PAs} = (51-60\degr), (237-243\degr)$). We also excluded a small region 
($281-283\degr$) that was a clear outlier during our fitting procedure because of the high radial correlated noise in the PSF-subtraction residuals. Along each cut, we extracted the radial flux density profile and identified the location of the peak. To improve robustness against noise, we fitted each profile with a Gaussian curve and refined the peak radius measurement to obtain a smoother representation of the disk's projected geometry.

The uncertainties in the peak brightness radii directly translate into uncertainties in the fitted ellipse parameters, as they are our chosen metric to fit. To estimate these uncertainties, we used Monte Carlo (MC) error propagation, adding synthetic noise to the data based on the per-pixel $1\sigma$ uncertainties provided by the \texttt{alicesaur} error maps. Then we refitted the radial profiles, following the process described above. The distribution of radii across all realizations was used to compute the standard deviation (STD) at each PA step.

To determine the disk’s geometry, an ellipse was fitted to these points by minimizing the $\chi^2$ value associated with the geometric distance between each point and its closest location on the ellipse. This closest location is determined by finding where the connecting vector is perpendicular to the ellipse’s tangent. The fitting simultaneously optimized the ellipse’s center, semi-major axis, eccentricity, and PA, starting from the assumption of a circular, face-on disk. To find the best parameters for the initial estimate, we applied a Markov chain Monte Carlo (MCMC, \citealt{mcmc}) approach using the \texttt{emcee} Python package (\citealt{emcee}) to sample the posterior distributions of the ellipse parameters. The likelihood function was constructed from the geometric residuals between observed surface brightness points and the ellipse model, weighted by their radial uncertainties.

With the projected ellipse parameters in hand, using Kowalsky's method for ellipse deprojection \citep{kowalsky},  we measured the true stellocentric distance $r$ and then multiplied the image with $r^2$ to obtain the illumination–corrected image. With the surface density obtained, we then proceeded with the refined ellipse fitting.

\subsubsection{Best-fit projected ellipse parameters}

We repeated the procedure outlined in the previous subsection, this time starting from a more informed initial estimate and working with a clearer, illumination-corrected image. However, another correction was needed. As the error maps were derived from the original image, we had to propagate them to the illumination-corrected image. This was done by first converting the errors into fractional uncertainties. The new error map was then obtained by multiplying these fractional uncertainties with the illumination-corrected image.

Starting from an informed initial estimate for the disk geometry, we applied the MCMC again. In Table~\ref{tab:projected_ellipse_vertical} the final parameter estimates are reported as the posterior median values with 68$\%$ confidence intervals (CIs). Convergence and sampling quality were assessed using the Gelman–Rubin statistic, autocorrelation times, acceptance fraction of the chains, and through examination of the marginalized posterior distributions, where the distributions are approximately symmetric and well constrained. The fitted ellipse based on these parameters can be seen in the right panel of Figure~\ref{fig:combined}.

\begin{table}[ht!]
\caption{\label{tab:projected_ellipse_vertical}Projected ellipse parameters in the sky plane.}
\centering
\renewcommand{\arraystretch}{1.2}
\begin{tabularx}{\columnwidth}{>{\raggedright\arraybackslash}X >{\raggedright\arraybackslash}X}
\hline\hline
Parameter & Value \\
\hline
Semi-major axis ($a'$) & $5.255 \pm 0.023$\arcsec, $194.6 \pm 0.8$~au \\
Axis ratio ($b'/a'$) & $0.90 \pm 0.01$ \\
Position angle ($\mathrm{PA}$) & $112.6^{+2.2}_{-2.3}$\,\textdegree \\
$x$ offset ($\Delta x$) & $0.006 \pm 0.020$\arcsec, $0.20 \pm 0.76$~au \\
$y$ offset ($\Delta y$) & $0.011 \pm 0.021$\arcsec, $0.42 \pm 0.78$~au \\
\hline
\end{tabularx}
\end{table}

\subsection{Deprojection of the ellipse}

\begin{figure}
    \centering
    \includegraphics[width=0.9\columnwidth]{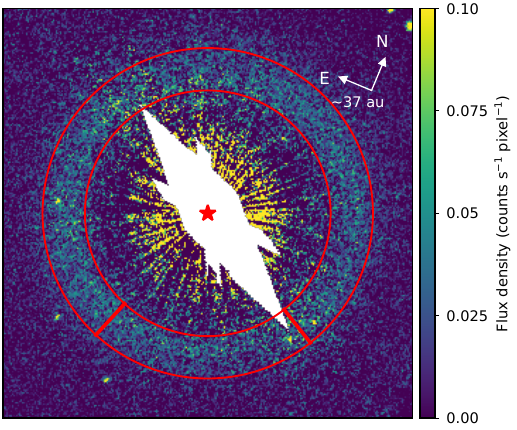}
    \caption{HD~170773 debris disk after deprojection to a face-on orientation. The disk has been rotated clockwise by 22.6$\degr$ compared to Figure~\ref{fig:combined} in the deprojection process so that the apparent semi-major axis is oriented horizontally. The region between the red circles indicates the full width at half maximum area limits, used to measure the azimuthal profile in Figure~\ref{fig:azim_profile}. The inner and outer circles are located at 163.6 and 220.0 au accordingly. The radial lines at PA 170$\degr$ and 240$\degr$ mark the boundaries within which the disk surface brightness and radial width begin to decrease relative to the rest of the disk.}
    \label{fig:fits_deproj}
\end{figure}

As mentioned previously, we adopted the Kowalsky's method \citep{kowalsky} for the ellipse deprojection. It is an analytic method of transforming the apparent ellipse parameters into a unique set of deprojected ellipse parameters, describing the true orientation of the apparent ellipse. The deprojected image is shown in Figure~\ref{fig:fits_deproj}. 

To estimate the errors for the deprojected ellipse parameters, we had to propagate the uncertainties from the best projected ellipse fits through the transformation that Kowalsky’s method performs. To do that, we used the posterior samples from the MCMC fit. Each sample of the projected ellipse parameters was individually transformed using Kowalsky’s method, producing a corresponding sample of deprojected orbital elements. This generated full posterior distributions for the inclination ($i$), longitude of ascending node ($\Omega$), and argument of pericenter ($\omega$), naturally reflecting the uncertainties and correlations from the sky-plane fit. Again, median values and 68\% CIs were then computed from these distributions to report the final deprojected parameters with uncertainties.

\begin{table}[ht!]
\caption{\label{tab:table_projected}Physical ring parameters.}
\centering
\renewcommand{\arraystretch}{1.2}
\begin{tabularx}{\columnwidth}{>{\raggedright\arraybackslash}X >{\raggedright\arraybackslash}X}
\hline\hline
Parameter & Value \\
\hline
Semi-major axis ($a$) & $5.255 \pm 0.023$\arcsec, $194.6 \pm 0.8$~au \\
Eccentricity ($e$) & $0.005 \pm 0.003$ \\
Inclination angle ($i$) & $25.5^{+1.0}_{-1.1}$\,\textdegree \\
Ascending node longitude ($\Omega$) & $112.6^{+2.2}_{-2.3}$\,\textdegree \\
Pericenter argument ($\omega$) & $-65^{+193}_{-84}$\,\textdegree \\
\hline
\end{tabularx}
\end{table}

Based on the corner plot of the posterior samples in Figure~\ref{fig:corner_deproj}, the marginal distributions of most parameters are approximately symmetric and well constrained. The joint distributions reveal only weak correlations, with the exception of a moderate degeneracy between the semi-major axis, $a,$ and eccentricity, $e$, which is expected in ellipse fitting. These results yield the parameter estimates reported in Table~\ref{tab:table_projected} as the median values with 68\% CIs.

One can notice the relatively high uncertainties for the argument of pericenter and question whether this parameter is well constrained or not. For disks with very low eccentricities, such as ours ($e = 0.005 \pm 0.003$), the orientation becomes almost degenerate: a nearly circular disk has no well-defined pericenter, so small changes in the projected ellipse can result in large variations in the derived argument of pericenter.

\section{Analysis and discussion}

\subsection{Disk geometry}
\label{sec:disk_geometry}

Our measurement of the disk's radius as $194.6 \pm 0.8$ au (Table~\ref{tab:projected_ellipse_vertical}) agrees with the value of $191.9\pm2.6$ au and $194.3^{+6.9}_{\text{-}7.9}$ au reported by \citet{MarinoARKS} and \citet{han26a}, respectively, for the ALMA Band 7 continuum observations
%with a difference of only $0.99\sigma$ ($1.40\%$), indicating excellent agreement.
The case is similar for the PA, as we found $112.6^{+2.2}_{\text{-}2.3}$ $\degr$ versus $113\pm3$$\degr$. 
%($0.11\sigma$). 
Furthermore, the stellocentric offsets of $\Delta x = 0.20 \pm 0.76$ au and $\Delta y = 0.42 \pm 0.78$ au are insignificant given the uncertainties and agree with the results from \citet{Sepulveda_2019} and \citet{MarinoARKS}. This indicates that the disk's geometrical center aligns with the stellar location. 

The case is different for our computed inclination angle of $25.5^{+1.0}_{-1.1}$ $\degr$ , which differs by $3.4\sigma$ compared to the ALMA result of $32.9\pm1.9\degr$. To investigate the origin of this difference, we repeated the inclination angle calculation following the same method described in the previous analysis for several cases: two of the most recent ALMA observation images \citep{MarinoARKS} with different spatial resolutions, and two smoothed versions of the original STIS image. The latter were produced by applying a Gaussian smoothing kernel with $\sigma = 1.5$ px, using kernel sizes of 5$\times$5 and 7$\times$7, respectively. Table~\ref{tab:inclination_angles} gives the computed inclination angles, which now show a closer agreement between STIS and ALMA. The likely cause of the initial discrepancy is that the ALMA inclination reported by \citet{MarinoARKS} is derived using a substantially different method that involves forward modeling a circumstellar disk with a Gaussian surface density distribution in the visibility plane of the millimeter data. Although this systematic uncertainty of a few degrees remains, it does not significantly impact our results, as it only marginally changes the scattering angles.

\begin{table}[ht!]
\caption{Inclination angle measurements with $1\sigma$ and $3\sigma$ CIs.}
\label{tab:inclination_angles}
\centering
\renewcommand{\arraystretch}{1.1}
\setlength{\tabcolsep}{3pt}
\begin{tabularx}{\columnwidth}{@{}>{\raggedright\arraybackslash}p{0.38\columnwidth} >{\raggedright\arraybackslash}X >{\raggedright\arraybackslash}X >{\raggedright\arraybackslash}X@{}}
\hline\hline
Image & Incl. angle (\textdegree) & 68.3\% CI & 99.7\% CI \\
\hline
ALMA (0.743\arcsec\ res.)  & 25.69 & $-1.3,\ +1.2$ & $-4.3,\ +3.3$ \\
ALMA (0.425\arcsec\ res.)  & 26.49 & $-1.1,\ +1.1$ & $-3.9,\ +3.0$ \\
STIS ($5\times5$ Gaussian) & 28.63 & $-1.1,\ +0.9$ & $-2.9,\ +2.6$ \\
STIS ($7\times7$ Gaussian) & 28.14 & $-1.0,\ +1.0$ & $-3.0,\ +2.8$ \\
STIS original              & 25.50 & $-1.1,\ +1.0$ & $-3.3,\ +2.9$ \\
\hline
\end{tabularx}
\end{table}

\subsection{Azimuthal flux density profile}   

\begin{figure}
    \centering
    \includegraphics[width=\hsize]{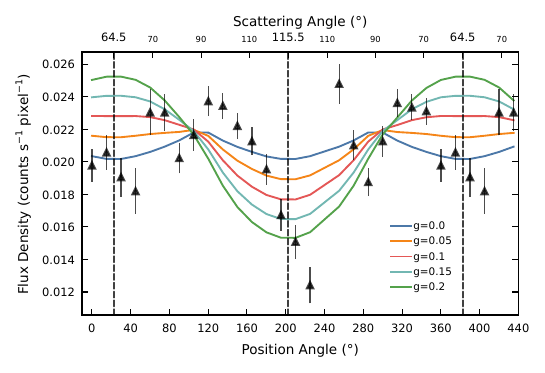}
    \caption{Azimuthal flux density profile of the dust belt as a function of PA and scattering angle, compared against models using different Henyey–Greenstein anisotropy ($g$) parameters. The PA axis is extended to 440$\degr$ by re-plotting the points from 0 to 80$\degr$. Black triangles indicate the median values within 15$\degr$ wedges spanning 163.6--220 au, corresponding to the FWHM limits we determined. Error bars represent the standard error of the median flux density within each wedge. The vertical dashed lines correspond to the minimum (64.5 $\degr$) and maximum (115.5 $\degr$) scattering angles. A measurement at PA=240$\degr$ is not made because the occulting mask partially blocks the 15$\degr$ measurement wedge. (Figure~\ref{fig:combined}).}
    \label{fig:azim_profile}
\end{figure}

The azimuthal flux density profile is the product of the dust surface density and the scattering phase function at a given scattering angle. We construct the profile by measuring the median disk flux density in wedges 15$\degr$ wide (Figure~\ref{fig:azim_profile}) and 10$\degr$ wide (Figure~\ref{fig:70deg_v1}). Correlated noise produces variations of a few percent in the profile and within these uncertainties the profile is relatively flat. The exception is a significant dip in flux density within the PA sectors centered at 195$\degr$, 210$\degr$ , and 225$\degr$.

Since this dip sector is $\sim$90$\degr$ away from the PA of the semi-major axis, a dip in this region may arise from asymmetric scattering of a uniform ring rather than a decrease in dust surface density. We tested five Henyey-Greenstein (H--G) models with the anisotropy factor ($g$) ranging from $0.0$ to $0.2$ with a step of $0.05$. 

Scale factors were derived via weighted least-squares fits, with weights $w_i = 1/\sigma_i^2$, where $\sigma_i$ is the standard error of the median for each bin. The model with $g = 0.05$ yields the smallest reduced $\chi^2$, though the value of 6.36 indicates a poor fit (Table~\ref{tab:chi_squared_analysis}).
The three measurements of flux density in the dip sector are substantially below the $g$=0.05 model (Figure~\ref{fig:azim_profile}). The $g$=0.2 model, which has a stronger anisotropy to better reproduce the dip, is a very poor fit overall, with $\chi^2$ = 14.01. This suggests that the dip sector represents a decrease in dust surface density. When the dip sector is excluded from the model fitting, the isotropic model achieves the lowest $\chi^2$ of 3.48 (Table~\ref{tab:chi_squared_analysis}). This value is still relatively large because the uncertainties for each measurement do not reflect the correlated noise around the belt. Nevertheless, our experiment rules out $g \gtrsim 0.1$ and it is not certain which side of the belt lies out of the sky plane if the scattering phase function is isotropic.

A key caveat is that the phase functions that are observed over a wide range of scattering angles, such as for Zodiacal light and Saturn's rings, are not necessarily best fit by a single H-G phase function \citep{Hughes/Gaspard}. Instead, these phase functions are relatively flat except for a forward scattering component that is evident only at scattering angles $\lesssim$50$\degr$, which is impossible to probe for HD 170773 since the scattering angles are restricted to the range $64.5\degr - 115.5\degr$ (Figure~\ref{fig:azim_profile}). On the other hand, the empirical phase functions compiled by \citet{Hughes/Gaspard} show $\gtrsim$20\% variations from $64.5\degr$ to $115.5\degr$  , which are much higher than the few percent variations measured for HD 170773 (Figure~\ref{fig:azim_profile}).

For comparison, the dust belt surrounding HD 107146 (SpT=G2V, $d$=27.5 pc) has a similar inclination to the line of sight ($25\pm5\degr$) and probes a comparable range of scattering angles to HD 170773 but shows an azimuthal asymmetry that is fit with $g=0.2-0.3$ \citep{ardila04a}. HD 181327 (SpT=F6V, $d$=47.8 pc) also has a similar inclination ($28.5\pm2\degr$) and the azimuthal profile shows a substantial forward-scattering component that is fit with a two-component H-G phase function \citep{stark14}. The only other debris disk with a phase function known to be as isotropic as HD 170773 surrounds the G9V star HD 53143 \citep{stark23a}.

\begin{figure}
    \centering
    \includegraphics[width=\hsize]{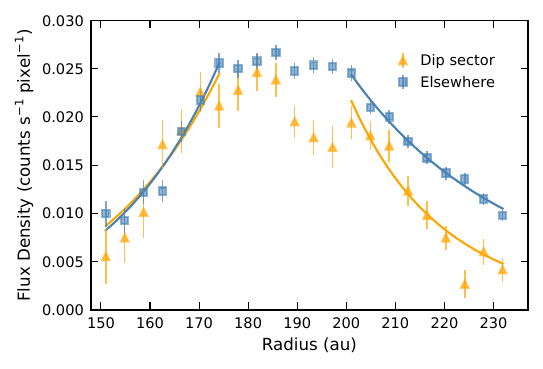}
    \caption{Radial profile of the non-illumination corrected flux density, using median-binned annuli of width $\Delta r \approx 2.05$ pixels (0.104''= 3.85 au). The error bars are calculated as in Figure~\ref{fig:azim_profile}. Power-law fits were performed approximately over the areas 150--175 au and 200--230 au, excluding the plateau area (175--200 au). Orange points mark the "dip sector" (PA = 170$\degr$–-240$\degr$), while blue points show the "elsewhere" section (all other azimuths). The power-law indices are reported in Table~\ref{tab:powerlaw_comparison}. 
}
    \label{fig:noncorrected}
\end{figure}

\begin{table}[ht!]
\caption{\label{tab:chi_squared_analysis}(H--G) model fits to the azimuthal density profile.}
\centering
\renewcommand{\arraystretch}{1.15}
\setlength{\tabcolsep}{5pt}
\begin{tabular}{lrr}
\hline\hline
Model &
\begin{tabular}[t]{@{}r@{}}$\chi^2_\mathrm{red}$\\(full belt)\end{tabular} &
\begin{tabular}[t]{@{}r@{}}$\chi^2_\mathrm{red}$\\(dip sector excluded)\end{tabular} \\
\hline
$g=0.00$ & 7.43  & 3.48  \\
$g=0.05$ & 6.36  & 4.35  \\
$g=0.10$ & 7.18  & 6.73  \\
$g=0.15$ & 9.81  & 10.54 \\
$g=0.20$ & 14.01 & 15.59 \\
\hline
\end{tabular}
\end{table}
    
\subsection{Radial profiles}

We characterized the radial profile of the ring by measuring the median value of flux density in concentric annuli with a radial width of approximately 2.05 pixels (3.8 au). However, we separated the dip sector measurements in a PA range 170$\degr$ -- 240$\degr$ from the rest of the belt (Figure~\ref{fig:noncorrected}). The radial profile for the rest of the belt ("elsewhere") features a plateau in the flux density belt between approximately 175 au and 200 au radius. The eight measurements defining the plateau have a median flux density of 0.0253$\pm$0.0007 counts s$^{-1}$ pixel$^{-1}$. This plateau in the flux density translates to a $+2$ power-law index for the dust surface density. 

\begin{figure*}[ht!]
    \sidecaption
    \includegraphics[width=12cm]{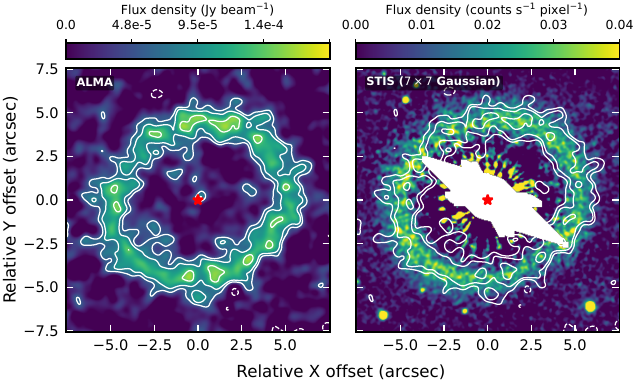}
    \caption{Overlay of ALMA millimeter continuum contours on HST/STIS optical scattered-light imaging. Left: ALMA Band 7 (0.8--1.0 mm) continuum image (0.74$\arcsec$ beam, 27.52 au) with contour lines of $\pm2\sigma$, $\pm3\sigma$ , and $\pm5\sigma$ emission \citep{MarinoARKS}. Right: ALMA contours overlayed on the STIS data. The ALMA data do not show evidence of a gap in disk structure southwest of the star.}
    \label{fig:contours}
\end{figure*}

The dip sector's inner radial profile is similar to elsewhere up to $\sim$175 au radius (Table~\ref{tab:powerlaw_comparison}), and has similar flux values to the plateau up to 186 au radius. However, three measurements of flux between 189 au and 197 au are significantly lower compared to elsewhere, with a median value 0.0179$\pm$0.0013 counts s$^{-1}$ pixel$^{-1}$. Its outer profile between 200 and 232 au radius is also fainter and steeper (Table~\ref{tab:powerlaw_comparison}). This means that the dip sector is $\sim$10 au narrower than elsewhere at the half-maximum value of 0.0127 counts s$^{-1}$ pixel$^{-1}$). The elsewhere full width at half maximum (FWHM) is $\sim$65 au (160 -- 225 au). Figure~\ref{fig:70deg_radial_v1} compares the radial profiles of four 70$\degr$ sectors around the belt to the dip sector, showing that the dip sector is consistently the narrowest segment of the belt. The ALMA data do not show a detectable dip in flux or a narrowing of the radial width in the dip sector region (Figure~\ref{fig:contours}).

Table~\ref{tab:powerlaw_comparison} also reports the power-law indices for the inner and outer belt edges when the data are illumination corrected by a factor of $r^2$, thereby approximating the face-on optical depth or surface density of the disk. The inner profile is significantly steeper than the outer profile, which contrasts against the ALMA continuum profiles where the inner and outer profiles are fit with power laws that have indices $5.6^{+1.0}_{\text{-}1.2}$ and $-11^{+2}_{\text{-}5}$, respectively \citep{han26a}. On the other hand, the ALMA FWHM (using the \texttt{frank} code for deprojection and deconvolution) of $70.8^{+1.6}_{\text{-}1.6}$ au  ($156.0^{+1.6}_{\text{-}1.6}-226.8^{+1.5}_{\text{-}1.6}$ au) agrees with our measurements for ''elsewhere'', indicating that sub-micron to millimeter-sized grains are spatially co-located. As mentioned in Section~\ref{sec:disk_geometry}, a key caveat for such comparisons is that the methods used to derive the disk geometry are very different between this work and the model-dependent ALMA analysis.

Our indices can be compared to the power-law fits that characterize the inner and outer edges of the debris belt  surrounding HD 181327  imaged with HST/STIS \citep{stark14}. The inner edge of its belt at $<$90 au in the deprojected illumination-corrected data has a power-law index of 7.0, which is less steep than the inner edge of HD 170773 ($9.95\pm0.78$). The outer edge of HD 181327 in the 95$-$140 au radial region has a power-law index ($-3.7$) that is similar to that of HD 170773 ($-3.91\pm0.26$). However, HD 181327 does not have a broad plateau and therefore there is no region characterized with a +2 index for the surface density. Additionally, HD 181327 has an outer halo with a power-law index $-$1.7 measured in the 150--250 au radial region. In summary, compared to HD 181327, the HD 170773 debris belt is more sharply truncated on the outside edge and has a 25-au wide central region where the surface density rises as $r^{2}$.

HD 107146  also has a broad debris belt with a low inclination to the line of sight that permits a deprojection and illumination correction to infer the surface density as a function of radius. \citet{ardila04a} fit the inner (80--130 au) and outer (130--185 au) belt edges with power laws that have indices $1.6\pm0.5$ and $-2.8\pm0.3$, respectively. With its much steeper profiles, HD 170773 has more in common with the architecture of HD 181327 than HD 107146.

Steep debris belt edges can be attributed to the dynamical influence of planetary companions where regions of overlapping resonances result in a chaotic instability zone that sweeps clear dust and parent bodies a few Hill radii from a planet  (e.g., \citealt{chiang09a, pearce22a}). In this framework, the steeper slope at the edge of HD 170773 could be indicative of lower mass planets sculpting the disk, compared to HD 181327 or HD 107146. A second possibility is for rings of enhanced dust production to arise from a transient stirring triggered by the growth of a Pluto-sized dwarf planet (e.g., \citealt{kenyon04a, kenyon08a}). A third paradigm involves a single catastrophic collision between two planetesimals that results in a belt of debris surrounding the star (e.g., \citealt{jackson14a, jones23a}). This is the only model that shows a narrowing of the belt width, which will be centered on the impact location. However, the model belt width narrows gradually on either side of the impact location, whereas HD 170773 has a distinct sector that is narrow while elsewhere has an approximately constant width.

\begin{table}[ht!]
\centering
\caption{\label{tab:powerlaw_comparison}Power-law indices for non-corrected and illumination-corrected data.}
\renewcommand{\arraystretch}{1.15}
\setlength{\tabcolsep}{4pt}
\begin{tabularx}{\columnwidth}{@{}>{\raggedright\arraybackslash}X >{\raggedright\arraybackslash}X >{\raggedright\arraybackslash}X >{\raggedright\arraybackslash}X@{}}
\hline\hline
Region & Distance (au) & Image & PL index \\
\hline
Elsewhere  & 150--175 & Non-corrected & $7.95 \pm 0.78$ \\
           &          & Ill-corrected & $9.95 \pm 0.78$ \\
Dip sector & 150--175 & Non-corrected & $7.3 \pm 1.9$ \\
           &          & Ill-corrected & $9.3 \pm 1.9$ \\
Elsewhere  & 200--232 & Non-corrected & $-5.91 \pm 0.26$ \\
           &          & Ill-corrected & $-3.91 \pm 0.26$ \\
Dip sector & 200--232 & Non-corrected & $-10.6 \pm 1.3$ \\
           &          & Ill-corrected & $-8.6 \pm 1.3$ \\
\hline
\end{tabularx}
\end{table}

A combination of processes may be the best explanation for the HD 170773 radial architecture. For example, while the +2 index surface density within the main part of the belt could reflect the mass distribution that planetesimals were born with, it is also very close to the +7/3 index surface density distribution that the planetesimals would tend to from collisional erosion \citep{kennedy10a}. Such a distribution arises irrespective of the birth distribution because collisional erosion is faster closer to the star. The inner edge would still need to be truncated by some other process, which could be the dynamical influence of an ice or gas giant planet orbiting interior to the dust belt \citep{pearce24a}. The outer edge would also need some explanation for its truncation. This could reflect the primordial planetesimal mass distribution, or arise because stirring (e.g., due to the formation of Pluto-sized objects within the disk or perturbations from more distance planets) has yet to be achieved at such large distances.

\begin{figure}[h!]
    \centering
    \includegraphics[width=0.9\columnwidth]{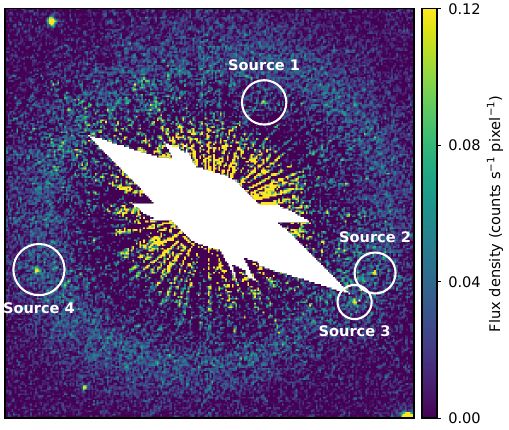}
    \caption{Highest signal-to-noise ratio point sources found in the radial range of the debris disk (white circles). A few other sources that can be noticed interior to the ring, however, they align along the same spikes or lines as the stellar PSF residuals, so they are most likely uncorrected bad pixels or noise, and we do not consider them as candidates.}
    \label{fig:companions}
\end{figure}

\begin{table}[ht!]
\centering
\caption{\label{tab:sources}Locations of apparent point sources near HD 170773.}
\renewcommand{\arraystretch}{1.05}
\setlength{\tabcolsep}{3pt}
\begin{tabular}{lrrrr}
\hline\hline
ID & RA ($^\circ$) & DEC ($^\circ$) & Sep ($\arcsec$) & PA ($^\circ$) \\
\hline
Source 1 & 278.254027 & $-39.891666$ & 3.625 & 334.0 \\
Source 2 & 278.252818 & $-39.893065$ & 5.238 & 250.1 \\
Source 3 & 278.253035 & $-39.893320$ & 5.097 & 238.1 \\
Source 4 & 278.256451 & $-39.893060$ & 5.404 & 109.0 \\
\hline
\end{tabular}
\end{table}

\subsection{Search for companions}

Figure~\ref{fig:companions} labels four candidate point sources located within the dust belt (Table~\ref{tab:sources}). Sources 2--4 were previously identified as background objects from deep $H$-band Gemini/Near-Infrared Coronagraphic Imager (NICI) coronagraphic imaging observations  (sources 1, 2, and 4, respectively, in \citealt{Wahhaj}). Since HD 170773 has a proper motion of 0.115$\arcsec$/yr toward PA=132.8$\degr$, our Source 1 was $\sim$1.4$\arcsec$ closer to the star when the Gemini data were obtained 14 years prior to the HST observations. At a separation of $\sim$2.2$\arcsec$ , the contrast curve for the Gemini data shows $\sim$1 mag decreased sensitivity compared to $>$3$\arcsec$ separation and therefore the source may not have been detectable at that epoch. If it were a common proper motion companion, then it would have been detected at a separation of $\sim$3.6$\arcsec$ since its optical flux is similar to the other three background objects detected with HST and Gemini. Overall, Source 1 is a likely background source.

We also attempted to identify these sources by querying VizieR \citep{vizier}, using the \texttt{astroquery} Python library \citep{astroquery}. We found a possible match for Source 1 in the XMM-Newton Slew Survey catalog \citep{xmmNewton} with a positional offset of 0.4$\arcsec$; however, without knowledge of the source's nature, we cannot determine whether it has a significant optical counterpart.
No matches were found for Sources 2–4. 

\citet{milli26a} also conducted a search for companions using archival (2018) from the Very Large Telescope / Spectro-Polarimetric High-contrast Exoplanet REsearch (VLT/SPHERE) $H$-band observations. They report a sensitivity limit of $\sim$50 $M_J$ between approximately 0.3$\arcsec$ (11 au) and 5.0$\arcsec$ (185 au) radius. Our candidate Source 1 would have been within the field of view of these observations but it was not identified as a candidate companion by \citet{milli26a}.

\section{Conclusions}

In this paper, we presented the first scattered-light imaging of HD 170773 debris disk with HST/STIS. The observations after PSF subtraction revealed a well-defined circular ring at a radius of $194.6 \pm 0.8$ au, consistent with the previous ALMA measurements. Through an iterative process involving stellar illumination correction and MCMC-based ellipse fitting, we deprojected the best-fit ellipse parameters using the Kowalsky's method to recover the true geometry of the disk. We found excellent agreement with earlier reports on the ring geometry derived from ALMA millimeter data. The azimuthal brightness distribution appears axisymmetric, showing no evidence of strong asymmetries or preferential scattering. However, a decrease in the belt width and surface density is found in a region southwest of the star. The four point sources identified within the belt are likely background stars. The radial profile analysis shows a plateau in flux density bounded by sharp inner and outer edges that suggest dynamical sculpting by an interior substellar companion and collisional erosion within the belt. 

\begin{acknowledgements}
    This research is based on observations from program GO-17479 made with the NASA/ESA Hubble Space Telescope obtained from the Space Telescope Science Institute, which is operated by the Association of Universities for Research in Astronomy, Inc., under NASA contract NAS 5-26555. PK and TME acknowledge support from HST-GO-17479. MW acknowledges the support of the Science and Technology Facilities Council grant UKRT1198. SM acknowledges funding by the Royal Society through a Royal Society University Research Fellowship (URF-R1-221669) and the European Union through the FEED ERC project (grant number 101162711). Views and opinions expressed are however those of the author(s) only and do not necessarily reflect those of the European Union or the European Research Council Executive Agency. Neither the European Union nor the granting authority can be held responsible for them.

\end{acknowledgements}

\bibliographystyle{aa}
\bibliography{references}

\begin{appendix}
\onecolumn
\section{Corner plot and multi-visit imaging data}

\begin{figure*}[ht!]
    \sidecaption
    \includegraphics[width=12cm]{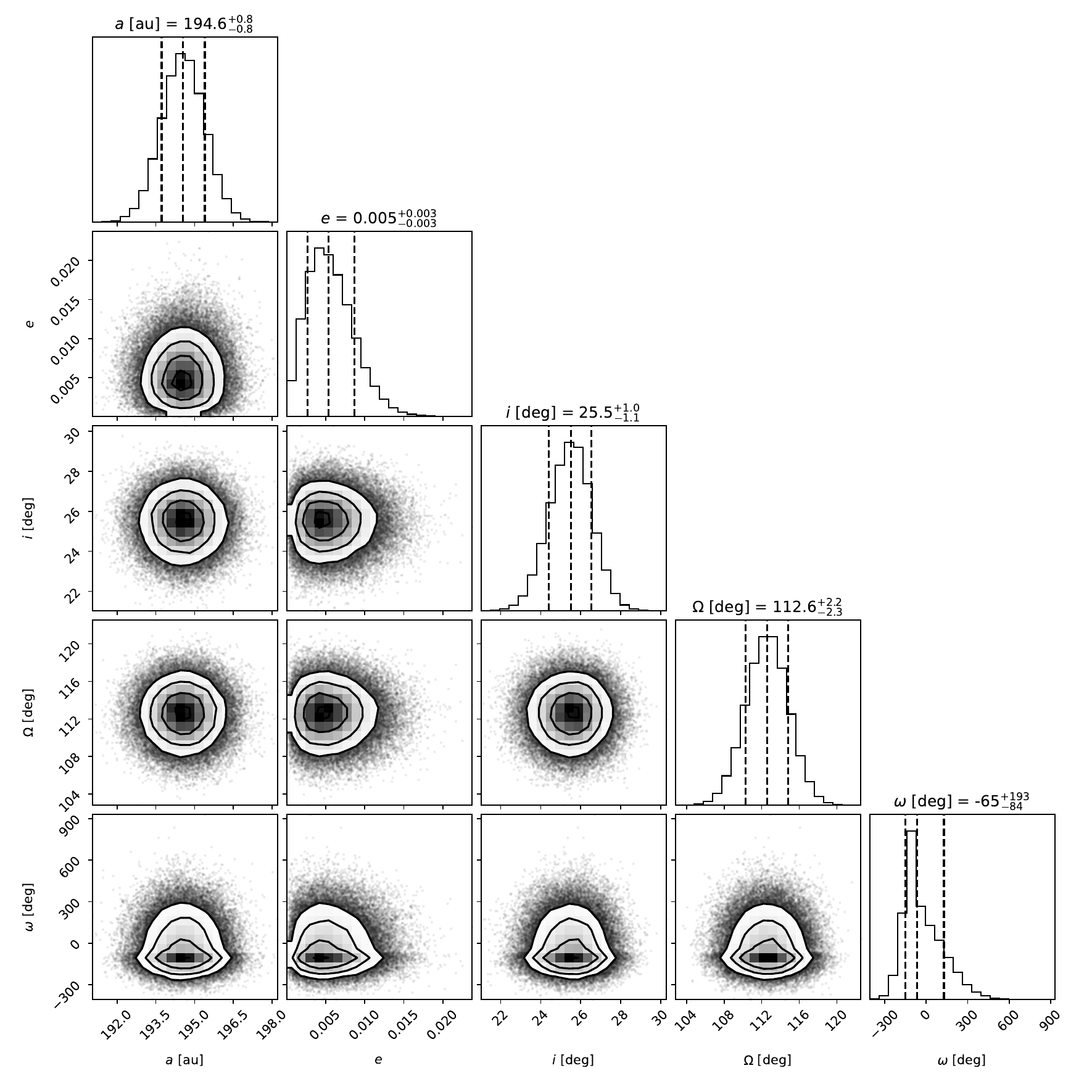}
    \caption{Corner plot showing the posterior distributions of the physical ring parameters derived from the ellipse fit and Kowalsky's method. The diagonal panels display the marginalized 1-D posterior probabilities for the semi-major axis ($a$), eccentricity ($e$), inclination ($i$), longitude of ascending node ($\Omega$), and argument of pericenter ($\omega$). Vertical dashed lines mark the 16\%, 50\%, and 84\% percentiles, with the corresponding median and uncertainties reported above each histogram. The off-diagonal panels show the 2-D joint posterior distributions between parameter pairs, with contours enclosing the 68.3\%, 95.5\%, and 99.7\% confidence levels.}
    \label{fig:corner_deproj}
\end{figure*}

\begin{figure}[ht!]
    \centering
    \includegraphics[width=\textwidth]{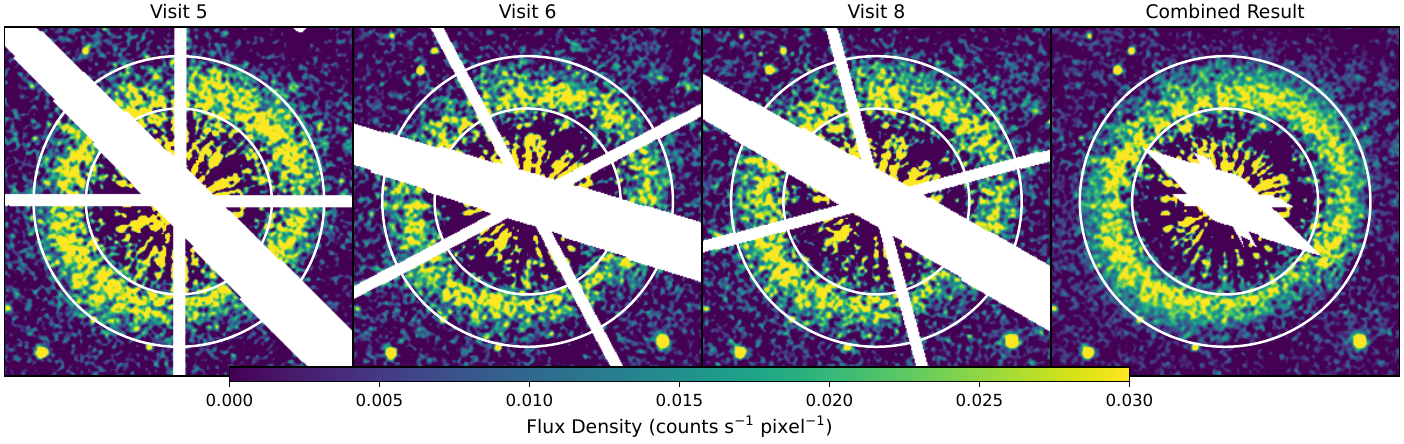}
    \caption{The PSF-subtracted data with a north-up orientation for each of the three visits obtained at three different roll angles of the telescope and the combined result used in the analysis. The images were smoothed using a 2D Gaussian kernel ($\sigma_x = \sigma_y = 1.5$ px, $5\times5$ px kernel size). The white masks block the occulting wedge and diffraction spikes. Both Visits 6 and 8 show the dip sector whereas in Visit 5 this region is mostly blocked by the occulting wedge.}
    \label{fig:2x2_projected}
\end{figure}

\clearpage
\section{Azimuthal and radial profile comparison of the dip sector}

\begin{figure}[h!]
    \centering
    \includegraphics[width=0.95\textwidth]{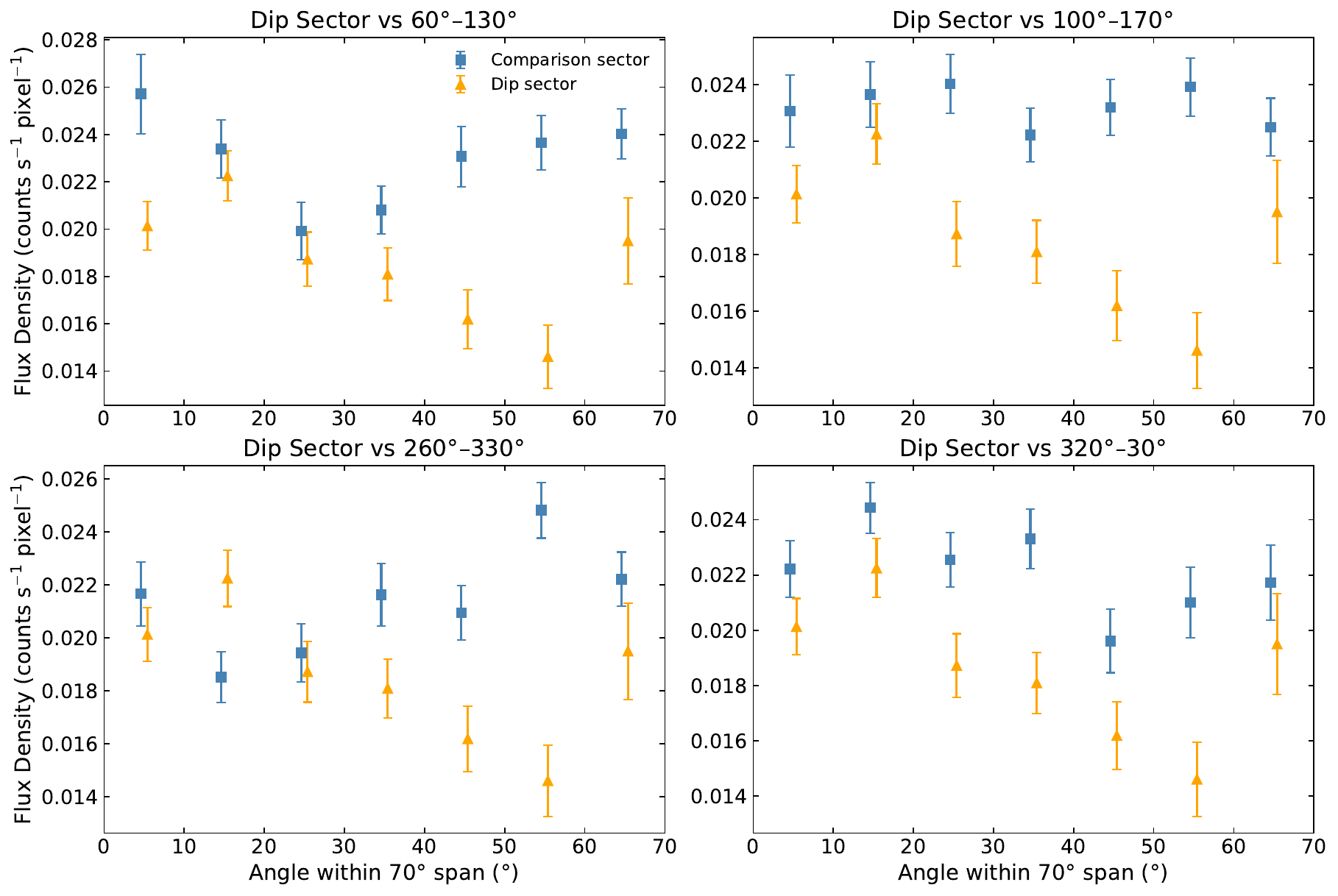}
    \caption{Azimuthal flux values within the 70$\degr$ span of the dip sector (orange triangles; PA = $170\degr-240\degr$) versus four other 70$\degr$ sectors around the belt (blue squares). Each measurement is the median pixel value within a 10$\degr$ wedge. A small offset has been introduced purely as a visual aid to make the error bars more visible.}
    \label{fig:70deg_v1}

    \vspace{0.2cm}

    \centering
    \includegraphics[width=0.95\textwidth]{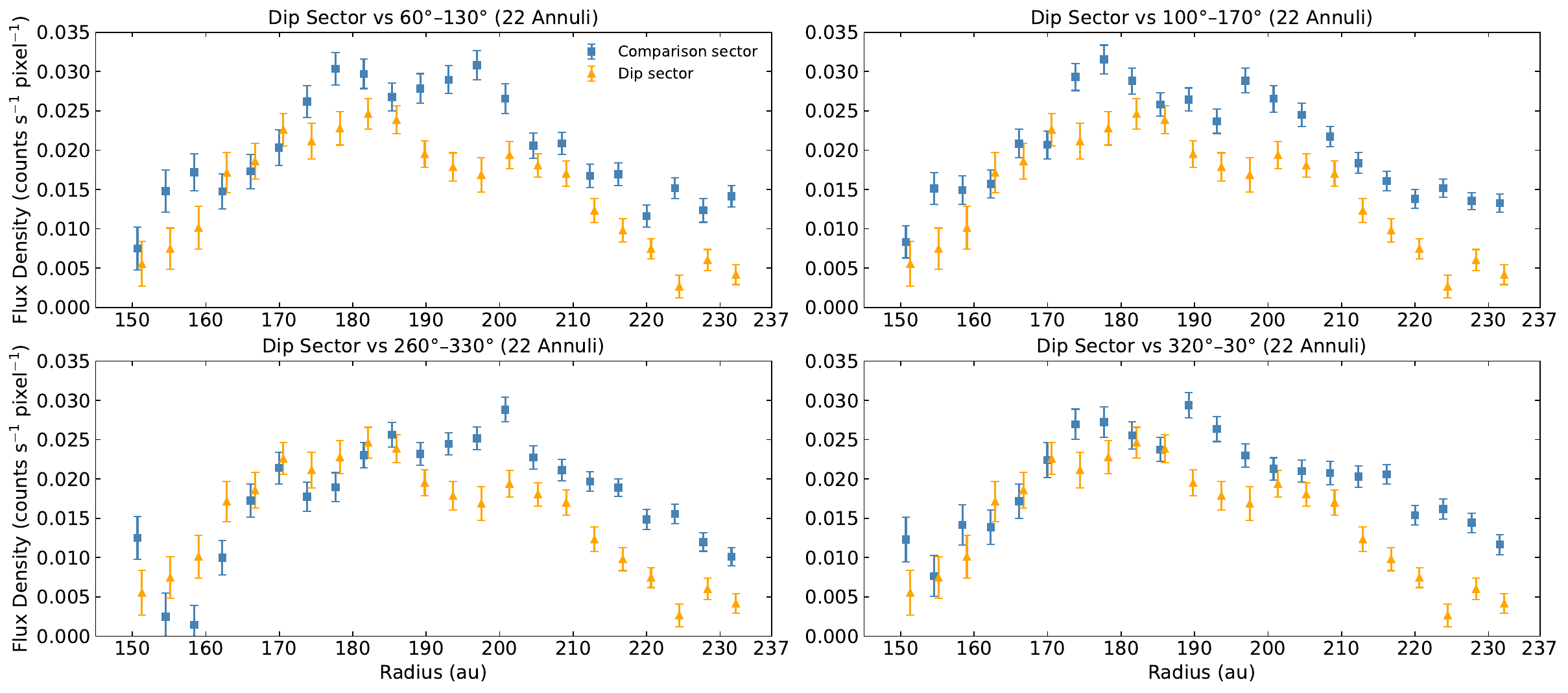}
    \caption{Radial profile measurements using 22 annuli (${\sim}$2.05 px, 3.85 au) within the 70$\degr$ span of the dip sector (orange triangles; PA = $170\degr-240\degr$) versus four other 70$\degr$ sectors around the belt (blue squares). The dip sector's outer profile is consistently narrower than the other four segments measured around the dust belt. A small offset has been introduced purely as a visual aid to make the error bars more visible.}
    \label{fig:70deg_radial_v1}

\end{figure}

\twocolumn
\clearpage

\end{appendix}
\end{document}